\documentclass[prl,twocolumn,superscriptaddress,nobibnotes]{revtex4-2}
\usepackage{hyperref}
\usepackage{graphicx}
\usepackage{physics}
\usepackage{mathrsfs}
\usepackage{amsmath}
\usepackage{amssymb}
\usepackage{amsfonts}
\usepackage{mathtools}
\usepackage{color}
\usepackage[normalem]{ulem}
\usepackage{xcolor}
\usepackage{xparse}
\usepackage[whole]{bxcjkjatype}

\hypersetup{colorlinks=true,citecolor=blue,linkcolor=blue,urlcolor=blue}

\newcommand{\im}{{\rm i}}

\begin{document} 

\title{Dynamical Imprints of Topology and Fermi Points on Bulk Entanglement Spectra}

\author{Yuta Nakatsu}
\email[Corresponding author: ]{yuta.nakatsu@uec.ac.jp}
\affiliation{Department of Engineering Science, University of Electro-Communications, Chofu, Tokyo 182-8585, Japan}

\author{Shion Yamashika}

\email[Corresponding author: ]{shion.yamashika@uec.ac.jp}
\affiliation{Department of Engineering Science, University of Electro-Communications, Chofu, Tokyo 182-8585, Japan} 

\author{Ryogo Hara}
\affiliation{Department of Engineering Science, University of Electro-Communications, Chofu, Tokyo 182-8585, Japan} 

\author{Shimpei Endo}
\affiliation{Department of Engineering Science, University of Electro-Communications, Chofu, Tokyo 182-8585, Japan} 
\affiliation{Institute for Advanced Science, University of Electro-Communications, Chofu, Tokyo 182-8585, Japan}

\begin{abstract}
We study how band topology constrains the bulk entanglement spectra of one-dimensional two-band topological insulators after quantum quenches, going beyond the boundary zero modes reflecting the bulk-edge correspondence. We derive an exact asymptotic expression for the entanglement spectral density in the hydrodynamic limit, thereby providing a spectrally resolved quasiparticle picture of entanglement growth. For band-insulating initial states, this expression yields a lower bound on the density of zero modes proportional to the change in the topological numbers, enforcing a gapless bulk spectrum for quenches across a topological phase boundary. For metallic initial states, in contrast, the bulk spectrum is always gapless irrespective of the band topology, owing to the occupation discontinuities that entangled quasiparticle pairs inherit from the Fermi points of the initial state. Our results establish band topology and the insulating or metallic nature of the initial state as two key ingredients governing bulk entanglement far from equilibrium. 
\end{abstract}
\maketitle

\raggedbottom
\textit{Introduction.}---
Topology has become a central concept in condensed-matter physics, linking the global structure of wavefunctions to macroscopic phenomena such as the quantum Hall effect~\cite{klitzing1980,thouless1982,simon1983,klitzing1986,haldane1988,xiao2010}. These phenomena are insensitive to microscopic details, reflecting the robustness of the underlying topological invariants~\cite{laughlin1981,avron1981,niu1985,avron1985,bellissard1994}. The topological invariants distinguish phases of matter  beyond the Landau paradigm and lead to their systematic classification according to symmetry and spatial dimension~\cite{altland1997,kane2005,schnyder2008,kitaev2009,ryu2010,hasan2010,qi2011,chiu2016,wen2017}. Beyond electronic materials, these topological phases can now be realized and explored in ultracold atom experiments and photonic systems, where the microscopic Hamiltonian can be precisely controlled~\cite{jotzu2014,joannopoulos2014,goldman2016,khanikaev2017,cooper2019,ozawa2019,ozawa2019-2}. 

Recent experimental developments have brought topological physics beyond equilibrium by providing direct access to coherent quantum many-body dynamics~\cite{greiner2002,polkovnikov2011,bloch2012,eisert2015,gross2017}. For example, topological phases with no equilibrium counterpart have been found to emerge in periodically driven systems~\cite{kitagawa2010,rudner2013,maczewsky2017,mukhrjee2017,wintersperger2020}. Topological phenomena have also been investigated in the context of quantum quench dynamics, where a sudden change of the Hamiltonian drives the system out of equilibrium~\cite{foster2013,caio2015,wang2017,flaschner2018}. In particular, for two-dimensional two-band systems, a non-equilibrium topological number constructed from the time-evolved state itself is shown to be equal to the difference between the Chern numbers of the initial and final Hamiltonians~\cite{chen2020,hu2020}. 

Entanglement provides a powerful probe of topological phenomena both in and out of equilibrium~\cite{kitaev2006,li2008,fidkowski2010,laflorencie2016,mcginley2018}.
Particularly informative is the entanglement spectrum, the eigenvalues of a subsystem's reduced density matrix~\cite{li2008}, which not only quantifies many-body entanglement but also resolves it into elementary constituents. In equilibrium, the Haldane phase, for example, is characterized by symmetry-protected degeneracies in the entanglement spectrum~\cite{pollmann2010,pollmann2012}. 
Out of equilibrium, the eigenmodes associated with the entanglement spectrum (entanglement modes) can carry signatures of band topology. The zero modes at the subsystem boundaries can persist long after a quench, reflecting the topology of the initial state~\cite{chung2013,chung2016}. Such boundary modes can also exhibit topologically protected crossings in the entanglement spectrum after quenches between distinct topological phases~\cite{gong2018,lu2019,pastori2020}, as a consequence of the bulk-edge correspondence. 

A crucial open question is how topology constrains entanglement dynamics beyond the bulk-edge correspondence. After a quench, or more generally during nonadiabatic dynamics, an extensive number of bulk entanglement modes emerge in addition to the localized edge modes~\cite{calabrese2005,eisler2007,fagotti2008,peschel2009,alba2017,calabrese2020,rottoli2025,travaglino2025,alba2025}. These bulk modes dominate the growth of entanglement toward the volume law, a process that characterizes paradigmatic dynamical phenomena such as quantum thermalization~\cite{deutsch2013,kaufman2016,dalessio2016} and many-body localization~\cite{znidaric2008,bardarson2012,serbyn2013,lukin2019,abanin2019}. Thus, the generic features of entanglement dynamics are carried by the bulk modes rather than by the few edge modes. The topological imprint on these bulk modes hinges on whether the initial state is an insulator or a metal, since only band insulators fully inherit the band topology. The two already differ fundamentally in equilibrium: insulators obey the entanglement area law, whereas metals violate it logarithmically owing to their Fermi points~\cite{jin2004,vidal2003,wolf2006, gioev2006}.

In this Letter, we investigate topological constraints on the bulk entanglement spectrum in the quench dynamics of one-dimensional two-band topological insulators for both band-insulating and metallic initial states. For band-insulating initial states, we show that the bulk entanglement spectrum must be gapless whenever the topological number changes across the quench. This follows from  a positive lower bound on the density of zero modes, which we obtain from an exact asymptotic expression for the entanglement spectral density in the hydrodynamic regime. For metallic initial states, in contrast, the spectrum is gapless irrespective of the band topology, owing to subleading modes originating from the occupation discontinuities of entangled quasiparticle pairs at the initial Fermi points. Band topology and Fermi points thus shape the entire structure of the entanglement spectrum through the many bulk modes rather than just the few at the edges. 

\textit{Setup.}---We consider the quench dynamics of a free-fermion chain with two orbitals per unit cell. The system is prepared in the ground state $\ket{\Psi_0}$ of the initial Hamiltonian $H_i$ at zero chemical potential, and then evolves under the post-quench Hamiltonian $H_f$. Both Hamiltonians take the following form 
\begin{equation}
 H_a=\int_{-\pi}^{\pi}\frac{dk}{2\pi}\,
 \boldsymbol{\Psi}_k^\dagger h_a(k)\boldsymbol{\Psi}_k,
 \quad a=i,f.
 \label{eq:H_i}
\end{equation}
Here $\boldsymbol{\Psi}_k=(a_k,b_k)^\mathsf{T}$, with $a_k$ and $b_k$ being the annihilation operators of fermions with momentum $k$ in the two orbitals, respectively. The matrices $h_i(k)$ and $h_f(k)$ are the $2\times2$ Bloch Hamiltonians. The state at time $t$ after the quench is given by $\ket{\Psi_t}=e^{-\im t H_f}\ket{\Psi_0}$. 

In one dimension, the band topology is characterized by an integer topological number (the winding number) in classes AIII and BDI, and by a $\mathbb Z_2$ topological number in class D~\cite{chiu2016}. If we write the traceless part of each Bloch Hamiltonian as $\boldsymbol d_a(k)\cdot\boldsymbol\sigma$ ($a=i,f$), with Pauli matrices $\boldsymbol\sigma=(\sigma_x,\sigma_y,\sigma_z)^{\sf T}$ acting in the orbital basis, chiral symmetry $\sigma_z h_a(k)\sigma_z=-h_a(k)$ constrains the Bloch vectors $\boldsymbol{d}_a$ to lie in the $x$-$y$ plane in class AIII. Class BDI additionally has time-reversal symmetry, $h_a(k)^*=h_a(-k)$. In both classes, the topological number is defined by $w_a=\int_{-\pi}^{\pi}(dk/2\pi)\,\partial_k\arg[d_{a,x}(k)+\im d_{a,y}(k)]$. In class D, only the particle-hole symmetry $\sigma_x h_a(k)^*\sigma_x=-h_a(-k)$ is imposed, and the $\mathbb Z_2$ topological number is defined as $w_a=(1-\operatorname{sgn}[d_{a,z}(0)d_{a,z}(\pi)])/2$. In the following, we assume that $H_i$ and $H_f$ belong to the same symmetry class. 

We study the entanglement between an interval $A$ consisting of $\ell$ unit cells and its complement $\bar A$. The subsystem is univocally described by the reduced density matrix $\rho_A(t)=\Tr_{\bar A}\ketbra{\Psi_t}$. Since both $H_i$ and $H_f$ are quadratic, the reduced density matrix can be written as $\rho_A(t)=e^{-H_A(t)}/\Tr e^{-H_A(t)}$ with $H_A(t)=\sum_{\alpha=1}^{2\ell}\varepsilon_\alpha(t)f_\alpha^\dagger f_\alpha$ being the entanglement Hamiltonian~\cite{peschel2003}. Here $\varepsilon_\alpha$ is the entanglement spectrum and $f_\alpha$ is the annihilation operator of the corresponding entanglement mode whose support is in $A$. The entanglement spectrum determines the entanglement entropy of $A$  through the relation $S_A=-\Tr \rho_A\log \rho_A=\sum_\alpha[\ln(1+e^{-\varepsilon_\alpha})+\varepsilon_\alpha/(1+e^{\varepsilon_\alpha})]$. Each entanglement mode thus contributes more to the entanglement between $A$ and $\bar A$ the smaller $|\varepsilon_\alpha|$, with the
maximum contribution $\ln 2$ at $\varepsilon_\alpha=0$.

Our goal is to clarify how the entanglement spectrum $\{\varepsilon_\alpha(t) \}_{\alpha=1}^{2\ell}$ evolves after the quench. To this end, we introduce the entanglement spectral density
\begin{equation}
 D(\nu)
 =\frac{1}{2\ell}\sum_{\alpha=1}^{2\ell}
 \delta\qty(\nu-\varepsilon_\alpha(t)).
 \label{eq:entanglement-dos}
\end{equation}
Unlike the entanglement entropy, $D(\nu)$
resolves the entanglement between $A$ and
$\bar A$ into individual modes, providing a
spectrum-level understanding of its dynamics.
For example, states with the same entanglement entropy can have different $D(\nu)$: a peak near $\nu=0$ reflecting concentration of strongly entangled modes, or a broad profile reflecting a mixture of strongly and weakly entangled modes. Moreover, $D(\nu)$ retains the full information of the spectrum: with $\varepsilon_\alpha$ sorted in ascending order, $\varepsilon_\alpha=F^{-1}(\alpha/(2\ell))$, where $F^{-1}$ is the inverse function of the cumulative distribution $F(\nu)=\int_{-\infty}^{\nu}d\mu\,D(\mu)$.

\begin{figure*}[t]
 \raggedright
 \includegraphics[width=0.95\textwidth]{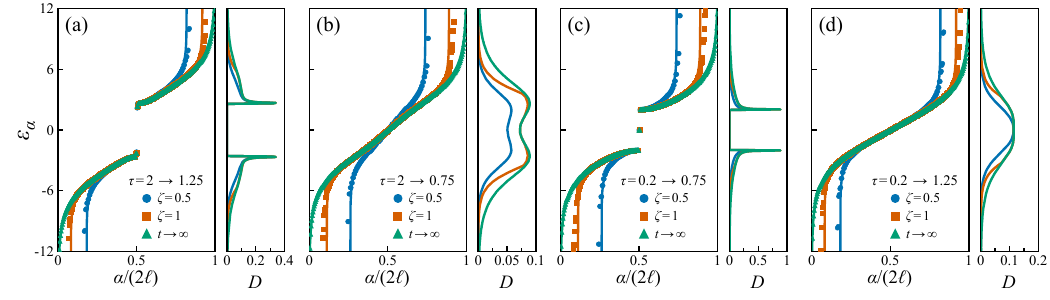}
 \caption{Entanglement spectrum $\varepsilon_\alpha$ (left) and its spectral density $D(\nu)$ (right) after quenches in the SSH model at half filling, with $\ell=128$. Each panel shows the ordered levels $\varepsilon_\alpha$ versus $\alpha/(2\ell)$ on the left and the density $D(\nu)$ on the right. The quenches are (a) $\tau:2\to1.25$ $(w_i=w_f=0)$, (b) $2\to0.75$ $(w_i=0,w_f=1)$, (c) $0.2\to0.75$ ($w_i=w_f=1$), and (d) $0.2\to1.25$ $(w_i=1,w_f=0)$. Symbols are the numerical results obtained from the two-point correlation matrix for $\zeta=0.5$ (blue circles), $\zeta=1$ (orange squares), and $t\to\infty$ (green triangles). Solid curves are the asymptotic expression in Eq.~\eqref{eq:asymptotic-dos}.}
 \label{fig:ssh}
\end{figure*}

\textit{Dynamics of entanglement spectrum.}---Our main result is that, when $H_i$ is gapped, the entanglement spectral density takes the following exact asymptotic form in the hydrodynamic limit $t,\ell\to\infty$ with $\zeta=t/\ell$ fixed [see Supplemental Material (SM)~\cite{sm} for the derivation]:
\begin{align}
 D(\nu)\sim
 \int_{-\pi}^{\pi}\frac{dk}{4\pi}\,
 x_\zeta(k)
 [\delta(\nu-\xi(k))+\delta(\nu+\xi(k))].
 \label{eq:asymptotic-dos}
\end{align}
Here, $x_\zeta(k)=\min(1,2\zeta|v(k)|)$ with $v(k)=\partial_k|\boldsymbol d_f(k)|$ being the post-quench group velocity, and $\xi(k)$ is given by
\begin{equation}
 \xi(k)=2 \tanh^{-1}\qty(
 \frac{\boldsymbol d_i(k)\cdot\boldsymbol d_f(k)}
 {|\boldsymbol d_i(k)||\boldsymbol d_f(k)|}).
 \label{eq:xi}
\end{equation}
Equation~\eqref{eq:asymptotic-dos} describes the spectral density of bulk entanglement modes, which extend over the entire subsystem and whose number grows linearly with $\ell$. The localized boundary modes discussed in Refs.~\cite{chung2013,chung2016,gong2018,lu2019,pastori2020} do not appear in Eq.~\eqref{eq:asymptotic-dos} because their weight in the spectral density vanishes in the hydrodynamic limit. 

Equation~\eqref{eq:asymptotic-dos} takes precisely the form of the quasiparticle picture~\cite{calabrese2005, fagotti2008, alba2017, calabrese2020} for the entanglement spectrum. In our two-band system, the quench creates entangled quasiparticle pairs, with one member in the upper band of $H_f$ and the other in the lower band~\cite{hara2026}. The two members then propagate with the group velocities of their respective bands. A pair contributes to the entanglement only when one member is in $A$ and the other is in $\bar A$. The factor $x_\zeta(k)$ in Eq.~\eqref{eq:asymptotic-dos} counts the number of such pairs. Thus, each pair with momentum $k$ shared between $A$ and $\bar A$ contributes to the entanglement spectrum at $\nu=\pm \xi(k)$. Our microscopic derivation of Eq.~\eqref{eq:asymptotic-dos} complements and extends the previous studies on single-band systems, where entanglement Hamiltonians~\cite{rottoli2025,travaglino2025} and spectra~\cite{alba2025} were obtained by assuming the quasiparticle picture. 

From Eq.~\eqref{eq:asymptotic-dos}, we find that the topology of the initial and post-quench Hamiltonians constrains the existence of the gap in bulk entanglement spectrum. Specifically, we obtain the following lower bound on $D(0)$: 
\begin{equation}
 D(0)\ge C_\zeta|\Delta w|,
 \quad C_\zeta=\frac{x_*}{\pi\Lambda}\geq 0,
 \label{eq:topological-dos-bound}
\end{equation}
where $\Delta w=w_i-w_f$ is the difference between the topological numbers before and after the quench, $x_*=\min_j x_\zeta(k_j)$, $\bullet' = \partial_k \bullet$, and $\Lambda=\max_j|\xi'(k_j)|$ with $k_j$ denoting the zeros of $\xi(k)$. 
The bound~\eqref{eq:topological-dos-bound} implies that a quench between Hamiltonians with different topological numbers necessarily renders the entanglement spectrum gapless, with a nonzero density of levels at $\nu=0$.

The bound~\eqref{eq:topological-dos-bound} originates from the zeros of $\xi(k)$ enforced by a change in the topological number across the quench. The zeros of $\xi(k)$ are the momenta at which the initial and final Bloch vectors are orthogonal, i.e., $\boldsymbol{d}_i(k)\cdot \boldsymbol{d}_f(k)=0$, corresponding to the critical momenta of dynamical quantum phase transitions~\cite{vajna2015}.
In classes AIII and BDI, the Bloch vectors lie in the $x$-$y$ plane, and their relative angle winds by $2\pi \Delta w$ as $k$ traverses the Brillouin zone, giving at least $2|\Delta w|$ zeros of $\xi(k)$~\cite{vajna2015}. In class D, $|\Delta w|=1$ implies that $\boldsymbol{d}_i(k)\cdot \boldsymbol{d}_f(k)$ changes sign between $k=0$ and $\pi$. Since it is even in $k$ by particle-hole symmetry, this yields a pair of zeros at $\pm k_j$~\cite{vajna2015}.
Each zero $k_j$ of $\xi(k)$ contributes $x_\zeta(k_j)/[2\pi|\xi'(k_j)|]$ to $D(0)$. Summing these contributions and using $x_\zeta(k_j)\geq x_*$ and $|\xi'(k_j)|\leq \Lambda$, we arrive at the bound~\eqref{eq:topological-dos-bound}. 

In contrast, when the two topological numbers are equal ($\Delta w=0$), the bound~\eqref{eq:topological-dos-bound} becomes trivial and no longer rules out a gap in the entanglement spectrum. Near the edges of such a gap, the spectral density generically exhibits a van Hove singularity:
\begin{equation}
 D(\nu)\propto\frac{1}{\sqrt{|\nu|-\nu_{\mathrm g}}},
 \label{eq:van-hove}
\end{equation}
where $\nu_{\mathrm g}=\min_k|\xi(k)|>0$ is the gap edge. Equation~\eqref{eq:van-hove} implies that the bulk entanglement modes accumulate near the gap edges, where they contribute most to the entanglement entropy.

Equation~\eqref{eq:van-hove} can be derived by expanding $|\xi(k)|$ around its minimum at $k_0$ as $|\xi(k)|\simeq \nu_{\mathrm g}+a(k-k_0)^2$, where $a>0$. For $|\nu|$ just above $\nu_{\rm g}$, the equation $|\xi(k)|=|\nu|$ has two solutions near $k_0$, $k_\pm\simeq k_0\pm \sqrt{(|\nu|-\nu_{\rm g})/a}$. In the vicinity of $k_0$, the delta functions in Eq.~\eqref{eq:asymptotic-dos} can therefore be written as $\sum_{s=\pm} \delta(k-k_s)/|\xi'(k_s)|$, with $\xi'(k_s)\simeq 2\sqrt{a(|\nu|-\nu_{\rm g})}$. Substituting this into Eq.~\eqref{eq:asymptotic-dos} and performing the integral over $k$, we arrive at Eq.~\eqref{eq:van-hove}. 

In Fig.~\ref{fig:ssh}, we demonstrate our predictions by calculating the entanglement spectrum and its spectral density for the quench dynamics of the Su--Schrieffer--Heeger (SSH) model~\cite{su1979}, a prototypical one-dimensional topological
insulator in class BDI. The Bloch Hamiltonian of the SSH model is given by 
\begin{align}\label{eq:ssh}
 h(k)=\sigma_x(\tau+\cos k)+\sigma_y\sin k. 
\end{align}
The ground state of the SSH model is topological ($w=1$) for $|\tau|<1$, and trivial ($w=0$) for $|\tau|>1$. We find that the entanglement spectrum reconstructed from Eq.~\eqref{eq:asymptotic-dos} (solid curves) agrees well with the numerical results (symbols) obtained from the two-point correlation matrix already at $\ell=128$ (see SM~\cite{sm} for details of the numerical calculation). Figure~\ref{fig:ssh} also illustrates the
spectrally resolved quasiparticle picture: the spectral density builds up with time as more entangled quasiparticle pairs become shared between  $A$ and $\bar A$. 

In addition, Fig.~\ref{fig:ssh} clearly shows that the bulk entanglement spectrum depends qualitatively on the topology of $H_i$ and $H_f$. For the quenches within the same phase [Figs.~\ref{fig:ssh}(a) and \ref{fig:ssh}(c)], Eq.~\eqref{eq:asymptotic-dos} predicts a gap, and the density exhibits van Hove singularities at its edges, as described by Eq.~\eqref{eq:van-hove}. The in-gap zero modes in Fig.~\ref{fig:ssh}(c) are the boundary modes reported in Ref.~\cite{chung2013} and, as noted above, do not appear in the asymptotic spectral density in Eq.~\eqref{eq:asymptotic-dos}. For the quenches across the phase boundary [Figs.~\ref{fig:ssh}(b) and \ref{fig:ssh}(d)], in contrast, the entanglement spectrum is gapless, with a nonzero spectral density at $\nu=0$, as required by Eq.~\eqref{eq:topological-dos-bound}. This gap closing in the entanglement spectrum is reminiscent of a Lifshitz transition~\cite{lifshitz1960}, with $\nu=0$ playing the role of the Fermi level.

\textit{Entanglement gap closing by Fermi points.---}
We now relax the assumption of a gapped initial Hamiltonian and consider a metallic initial state, i.e.,
one with Fermi points. The Fermi sea in the initial state then restricts which entangled quasiparticle pairs the quench can create: at momenta where both bands are empty, there is no particle to excite, while at momenta where both bands are occupied, interband excitations are Pauli blocked. Such modes do not contribute to the entanglement spectral density at  leading order in $\ell$, and Eq.~\eqref{eq:asymptotic-dos} is therefore modified to 
\begin{equation}
 D(\nu)\sim\int_\Omega\frac{dk}{4\pi}\,
 x_\zeta(k)[\delta(\nu-\xi(k))+\delta(\nu+\xi(k))],
 \label{eq:dos-beyond-half-filling}
\end{equation}
where $\Omega$ is the set of momenta at which only the lower band of $H_i$ is occupied in the initial state.
When $\Omega$ contains no zero of
$\xi(k)$, the bulk entanglement spectrum is gapped at leading order in $\ell$ even when the topological numbers differ across the quench $\Delta w \neq 0$.

Beyond leading order in $\ell$, however, additional modes originating from the Fermi points appear inside this gap, closing it irrespective of $\Delta w$. Specifically, at fixed $\zeta=t/\ell$ with $2\zeta|v(k_F)|\neq1$, the spectral density inside the leading-order gap $\nu\in[-\nu_{\mathrm g},\nu_{\mathrm g}]$ ($\nu_\mathrm{g}=\min_{k\in \Omega}\abs{\xi(k)}$) predicted by Eq.~\eqref{eq:dos-beyond-half-filling} behaves as $D(\nu)\sim(\log\ell/\ell)\tilde{D}(\nu)$ with 
\begin{equation}
 \tilde{D}(\nu)
 =\frac{1}{8\pi^2}\sum_{k_F}\sum_{s=\pm1}
 \frac{1+s\Theta(2\zeta|v(k_F)|-1)}
 {1-e^{-|\xi(k_F)|-s\nu}},
 \label{eq:logarithmic-dos-correction}
\end{equation}
where the sum runs over the Fermi points $k_F$ of the initial state, and $\Theta(x)$ is the Heaviside function with $\Theta(0) = 0$ (see SM~\cite{sm} for the derivation). Equation~\eqref{eq:logarithmic-dos-correction} shows that the entanglement spectrum contains $O(\log \ell)$ modes within the leading-order gap  $\nu\in[-\nu_{\rm g},\nu_{\rm g}]$. These modes give a logarithmic contribution to the entanglement entropy in addition to the leading volume-law term.

The logarithmic correction described by Eq.~\eqref{eq:logarithmic-dos-correction} originates from the constraint that the
Fermi sea in the initial state imposes on quasiparticle-pair excitations.  In equilibrium, the discontinuity in band occupation at each Fermi point is known to produce algebraically decaying correlations and $O(\log \ell)$ scaling of the entanglement entropy~\cite{jin2004,vidal2003,wolf2006,gioev2006}. 
Out of equilibrium, the mode occupation of the
entangled pairs inherits this discontinuity, since the pairs are created only on one side of each Fermi point, i.e., within $\Omega$. As in equilibrium, this discontinuity yields the $O(\log\ell)$ in-gap modes in the entanglement spectrum and, accordingly, the logarithmic correction to the entanglement entropy.

To demonstrate Eqs.~\eqref{eq:dos-beyond-half-filling} and~\eqref{eq:logarithmic-dos-correction} for metallic initial states, we consider the Creutz ladder model~\cite{creutz1999}, whose Bloch Hamiltonian is 
\begin{multline}
    h(k)=2\mathbb{I}\cos(\Phi/2)\cos k\\
 +\sigma_x(t_{\rm v}+2t_{\rm d}\cos k)+2\sigma_y\sin(\Phi/2)\sin k,
 \label{eq:creutz-hamiltonian}
\end{multline}
where $t_\mathrm{d}$ and $t_\mathrm{v}$ are the hopping amplitudes along the diagonal bonds and rungs, respectively, $\Phi$ is the flux through each plaquette, and the hopping along the legs is set to unity. The traceless part of Eq.~\eqref{eq:creutz-hamiltonian} belongs to the same class (BDI) as the SSH model in Eq.~\eqref{eq:ssh}, with the topological number $w=1$ for $|t_\mathrm{v}|<2t_\mathrm{d}$ whereas $w=0$ for $|t_\mathrm{v}|>2t_\mathrm{d}$. However, since the first term in Eq.~\eqref{eq:creutz-hamiltonian} shifts the band energies, the ground state can have Fermi points. 

\begin{figure}[t]
 \raggedright
 \includegraphics[width=0.45\textwidth]{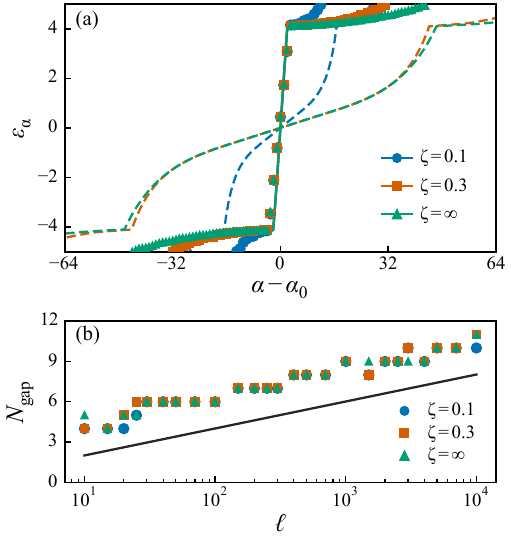}
 \caption{(a) Entanglement spectrum $\varepsilon_\alpha$ after quenches in the Creutz ladder model with $\ell=128$, plotted against $\alpha-\alpha_0$, where $\alpha_0$ labels the level closest to zero. The parameters are changed from $(t_{\rm v},\Phi)=(1,\pi/6)\to (2.5,\pi)$ at fixed $t_{\rm d}=1$, so that the initial state has Fermi points and the winding number changes from $w_i=1$ to $w_f=0$. Symbols are the numerical results obtained from the two-point correlation matrix. Solid and dashed curves are the analytical predictions of Eqs.~\eqref{eq:logarithmic-dos-correction} and \eqref{eq:asymptotic-dos}, respectively. (b) Number of entanglement modes $N_{\rm gap}$ within the leading-order gap  as a function of $\ell$. Symbols are the numerical result obtained by counting the modes with  $|\varepsilon_\alpha|<\nu_{\rm g}$, and the solid line is the analytical prediction $2\log\ell\int_{-\nu_{\rm g}}^{\nu_{\rm g}} d\nu \tilde{D}(\nu)$ from Eq.~\eqref{eq:logarithmic-dos-correction}, which is independent of $\zeta$.}
 \label{fig:Creutz}
\end{figure}

Figure~\ref{fig:Creutz} (a) shows the entanglement spectrum after a quench from $(t_\mathrm{v},\Phi)=(1,\pi/6)$ to $(2.5,\pi)$ at fixed $t_{\rm d}=1$. Here $H_i$ and $H_f$ have
$w_i=1$ and $w_f=0$, respectively, and the initial
state has Fermi points at $k_F\simeq 0.6\pi$. Although the topological number changes, the zeros of $\xi(k)$, located at $k\simeq \pm 0.76\pi$, lie outside $\Omega=[-k_F,k_F]$, so that Eq.~\eqref{eq:dos-beyond-half-filling} predicts a gap $|\nu|<\nu_{\rm g}\simeq 4.1$ at leading order in $\ell$. This contrasts with the smooth
zero crossing (dashed curves) that
Eq.~\eqref{eq:asymptotic-dos} would predict if the
Fermi points were neglected. The numerical results (symbols) indeed jump across this gap, but some modes remain inside it. As shown in Fig.~\ref{fig:Creutz} (b), their number $N_\mathrm{gap}$ increases logarithmically with $\ell$ and is consistent with Eq.~\eqref{eq:logarithmic-dos-correction} (solid line) up to an $\ell$-independent offset.

\textit{Conclusions.---}
We have shown that band topology constrains the bulk entanglement spectrum after quantum quenches in one-dimensional topological insulators, in addition to the boundary modes captured by the bulk-edge correspondence. For band-insulating initial states, the bulk entanglement spectrum is necessarily gapless when the quench changes the topological number, whereas it can remain gapped, with van Hove singularities at the gap edges, when the topological number is unchanged. For initial states with Fermi points, in contrast, the spectrum is gapless irrespective of the band topology, because entangled
quasiparticle pairs inherit occupation
discontinuities from these Fermi points. Band topology thus leaves its imprint on the bulk of the entanglement spectrum, but this imprint is masked when the initial state has Fermi points. 

Our results can be tested in current cold-atom experiments. The SSH model and the Creutz ladder have already been realized~\cite{meier2016,kang2020}, and for the number-conserving Gaussian states considered here, the entanglement spectrum can be reconstructed from the particle-number distribution in a subsystem~\cite{capizzi2023}. More broadly, the topological constraints we have identified may extend to other classes of topological matter, such as higher-dimensional topological insulators and topological superconductors. Pursuing these directions would pave the way toward a general understanding of how topology shapes entanglement structure far from equilibrium.

~

\textit{Acknowledgments.---}
SY acknowledges support from JSPS KAKENHI Grant Numbers~JP25K23355 and  JP26K17050. SE acknowledges support from JGC-Saneyoshi Scholarship Foundation, Matsuo Foundation, and JSPS KAKENHI Grant Numbers~JP25K00217.

~

\textit{AI disclosure.---}
We used GPT-6.2 Sol and GPT-6.2 Astra (OpenAI) via Codex to assist with the derivations of the analytical results and with writing the code for the numerical calculations shown in Figs.~\ref{fig:ssh} and \ref{fig:Creutz}. We also used Claude Opus 5.5 (Anthropic) to check and polish the English of the manuscript. We directed all uses of these tools and checked every step of the derivations by hand, and independently verified the numerical results using separate small-scale codes.  The authors take full responsibility for the manuscript.

\newpage
~
\newpage

\setcounter{page}{1}
\setcounter{secnumdepth}{2}
\onecolumngrid
\newcounter{equationSM}
\newcounter{figureSM}
\newcounter{tableSM}
\stepcounter{equationSM}
\setcounter{equation}{0}
\setcounter{figure}{0}
\setcounter{table}{0}
\setcounter{section}{0}
\makeatletter
\renewcommand{\theequation}{\textsc{sm}-\arabic{equation}}
\renewcommand{\thefigure}{\textsc{sm}-\arabic{figure}}
\renewcommand{\thetable}{\textsc{sm}-\arabic{table}}
\renewcommand{\thesection}{\Roman{section}}
\makeatother

\begin{center}
{\Large\bf Supplemental Material for\\~\\
``Dynamical Imprints of Topology and Fermi Points on Bulk Entanglement Spectra''}
\end{center} 

\section{Asymptotic expression for entanglement spectral density}\label{sec:asymptotic_dos}
Here, we provide the details of the derivation of Eq.~\eqref{eq:asymptotic-dos} in the main text. Since the time-evolved state is Gaussian in the present setup, the reduced density matrix $\rho_A$ can be univocally determined by the two-point correlation matrix $\Gamma$ whose entries are given by 
\begin{align}\label{eq:Gamma}
    \Gamma_{ii'}= 2\bra{\Psi_t}\boldsymbol{\psi}_i \boldsymbol{\psi}_{i'}^\dag\ket{\Psi_t}-\delta_{i,i'}\sigma_0, 
\end{align}
where $i,i'\in A$, $\boldsymbol{\psi}_i=\frac{1}{\sqrt{L}}\sum_k e^{\im ki} \boldsymbol{\Psi}_k$ with $L$ being the number of the unit cells, and $\sigma_0$ is the $2\times 2$ identity matrix. Evaluating each entry in Eq.~\eqref{eq:Gamma} and taking the thermodynamic limit $L\to\infty$, we obtain the two-point correlation matrix in the block-Toeplitz form as 
\begin{align}\label{eq:Gamma_toeplitz}
    \Gamma_{ii'}
    = 
    \int_{-\pi}^\pi \frac{dk}{2\pi} 
    e^{\im  k(i-i')}
    \mathcal{G}(k,t), 
\end{align}
with the $2\times 2$ symbol
\begin{align}
    \mathcal{G}(k,t)
    = 
    \sigma_z r(k) - \sigma_x e^{2\im t \sigma_z |\boldsymbol{d}_f(k)|}\sqrt{1-r(k)^2}, \quad r(k)=\frac{\boldsymbol{d}_i(k)\cdot \boldsymbol{d}_f(k)}{\abs{\boldsymbol{d}_i(k)}\abs{\boldsymbol{d}_f(k)}}. 
\end{align}
If we denote as $\mu_\alpha$ the $\alpha$-th eigenvalue of $\Gamma$, it is directly related to the entanglement spectrum as 
\begin{align}\label{eq:ES_and_Gamma}
    \varepsilon_\alpha=2\tanh^{-1}(\mu_\alpha). 
\end{align}
The numerical results in Figs.~\ref{fig:ssh} and \ref{fig:Creutz} are obtained by numerically calculating the eigenvalues of the two-point correlation matrix in Eq.~\eqref{eq:Gamma_toeplitz} and substituting them into Eq.~\eqref{eq:ES_and_Gamma}.  

Using Eq.~\eqref{eq:ES_and_Gamma}, Eq.~\eqref{eq:entanglement-dos} can be rewritten as 
\begin{align}
    D(\nu) 
    = \frac{1}{2\ell}\sum_{\alpha=1}^{2\ell} 
    \delta(\nu-2\tanh^{-1}(\mu_\alpha))
    =
    \frac{1}{4\ell}\sech^2\qty(\frac{\nu}{2}) \sum_{\alpha=1}^{2\ell}
    \delta\qty(\tanh(\frac{\nu}{2})-\mu_\alpha). 
\end{align}
The above equation shows that, the entanglement spectral density is related to the spectral density of the two-point correlation matrix $D_\Gamma(\mu)=\frac{1}{2\ell}\sum_\alpha\delta(\mu-\mu_\alpha)$ as 
\begin{align}\label{eq:dos_and_dos}
    D(\mu)=\frac{1}{2}\sech^2\qty(\frac{\mu}{2}) D_\Gamma\qty(\tanh\qty(\frac{\mu}{2})). 
\end{align}

The problem now reduces to evaluating $D_\Gamma(\mu)$ in the hydrodynamic limit. To this end, we consider the trace moment of the two-point correlation matrix $\Tr[\Gamma^{2m}]$. 
On one hand, the trace moments can be written in terms of the spectral density as
\begin{align}\label{eq:Tr_moments_dos}
    \frac{\Tr[\Gamma^{m}]}{2\ell}
    = 
    \int_{\mathbb{R}}d\mu D_\Gamma(\mu)\mu^m. 
\end{align}
On the other hand, the trace moments have the following asymptotic form in the hydrodynamic limit (see Eq.~(98) in Ref.~\cite{calabrese2012}): 
\begin{align}\label{eq:Tr_moments_asymptotic}
    \lim_{\substack{t,\ell\to\infty \\ t/\ell=\zeta}}\frac{\Tr[\Gamma^{m}]}{2\ell}
    = 
    \begin{dcases}
        \int_{-\pi}^\pi 
    \frac{dk}{4\pi}[(1-x_\zeta(k))+x_\zeta(k)((-r(k))^m + r(k)^m)] & m=\mathrm{even} \\
    0 & m=\mathrm{odd}
    \end{dcases}.
\end{align}
Comparing Eqs.~\eqref{eq:Tr_moments_asymptotic} and \eqref{eq:Tr_moments_dos}, we obtain the asymptotic form of the spectral density of the two-point correlation matrix as 
\begin{align}\label{eq:Gamma_dos}
    D_\Gamma(\mu)
    \sim 
    \int_{-\pi}^\pi 
    \frac{dk}{4\pi}
    \qty([1-x_\zeta(k)][\delta(\mu-1)+\delta(\mu+1)]+x_\zeta(k)[\delta(\mu-r(k))+\delta(\mu+r(k))]). 
\end{align}
Substituting Eq.~\eqref{eq:Gamma_dos} into Eq.~\eqref{eq:dos_and_dos}, we arrive at Eq.~\eqref{eq:asymptotic-dos}. 

\section{Logarithmic correction to entanglement spectral density}
Here, we provide the details of the derivation of Eq.~\eqref{eq:logarithmic-dos-correction} in the main text. When the initial state is gapless, the two-point correlation matrix is given by the block-Toeplitz matrix: 
\begin{align}
    \Gamma_{ii'}= \int_{-\pi}^\pi \frac{dk}{2\pi}e^{\im k(i-i')}\tilde{\mathcal{G}}(k,t),
\end{align}
where
\begin{align}\label{eq:symbol_fermi_point}
    \tilde{\mathcal{G}}(k,t)
    = 
    \sigma_0+\chi_{\Omega}(k)[\mathcal{G}(k,t)-\sigma_0]
\end{align}
is the $2\times 2$ Toeplitz symbol. 
Here, $\chi_\Omega(k)$ is the indicator function such that 
\begin{align}
    \chi_\Omega(k) = \begin{cases}
        1 & k\in \Omega, \\
        0&\text{otherwise}.
    \end{cases}
\end{align}
Note that $\tilde{\cal G}(k,t)$ is discontinuous at the edges of $\Omega$, which coincide with the Fermi points in the initial state. This discontinuity yields the logarithmic correction to the entanglement spectral density as we will see below. 

To evaluate the spectral density of the two-point correlation matrix generated by $\tilde{\cal G}(k,t)$, we first rewrite the spectral density of the two-point correlation matrix by using the identity
\begin{align}
   \Delta(z):=\log\det[zI-\Gamma]=\sum_{\alpha=1}^{2\ell}\log(z-\mu_\alpha). 
\end{align}
Taking the derivative of $\Delta(z)$ with respect to $z$, we obtain 
\begin{align}
    \partial_z \Delta(z) = \sum_{\alpha=1}^{2\ell}\frac{1}{z-\mu_\alpha}. 
\end{align}
Therefore, using the formula $-\frac{1}{\pi}\Im(1/(x+\im 0))=\delta(x)$, we obtain 
\begin{align}\label{eq:Delta_and_Gamma_dos}
    -\frac{1}{2\ell\pi}\Im[\partial_z \Delta(\mu+\im 0)]= \frac{1}{2\ell}\sum_{\alpha=1}^{2\ell}\delta(\mu-\mu_\alpha)=D_\Gamma(\mu). 
\end{align}

To obtain the asymptotic form of $\Delta(z)$, we use the Fisher-Hartwig formula~\cite{fisher1969}. This formula states that, for a $n$-dimensional Toeplitz matrix $\mathrm{T}[g]$, whose entries are given by $\mathrm{T}[g]_{ij}=\int_{-\pi}^\pi\frac{dx}{2\pi}e^{\im x(i-j)}g(x)$ with $g(x)$ being a scalar function, its determinant at large $n$ behaves as 
\begin{align}\label{eq:FH_formula}
    \log\det \mathrm{T}[g]=an + b\log n  +O(1), 
\end{align}
where $a=O(1)$ and 
\begin{align}\label{eq:FH_formula_coef}
    b=\frac{1}{4\pi^2}\sum_{r=1}^R \qty(\log\frac{g(x_r-0)}{g(x_r+0)})^2. 
\end{align}
Here, $x_1,x_2,...,x_R$ are the discontinuous points of $g(x)$. 

We note that, according to the Fisher-Hartwig formula in Eqs.~\eqref{eq:FH_formula} and \eqref{eq:FH_formula_coef}, the logarithmic correction to the Toeplitz determinant originates only from the contribution of the discontinuous points of its symbol. 
This means that, if a function $h(x)$ coincides with $g(x)$ at the discontinuous points $x=x_{1\sim R}$, the logarithmic term of the Toeplitz determinant of $h(x)$ is the same as that of $g(x)$ even if they are different for all $x\neq x_{1\sim R}$. 
Using this property, we replace the symbol in Eq.~\eqref{eq:symbol_fermi_point} with 
\begin{align}
    \mathcal{G}_F(k):=\sigma_0+\chi_{[-k_F,k_F]}(k)[M(k-k_F)-\sigma_0], \label{eq:symbol_fermi_approximation}
\end{align}
where $k_F$ is a Fermi point in the initial state and 
\begin{align}\label{eq:M}
    M(k-k_F)=\sigma_z r(k) -\sigma_x e^{2\im t |v_F| (k-k_F)\sigma_z}\sqrt{1-r(k)^2}, 
\end{align}
with $|v_F|$ being the group velocity of the post-quench Hamiltonian at $k=k_F$. Since $\tilde{\cal G}_F$ coincides with $\tilde{\cal G}$ in the vicinity of the Fermi point $k=k_F$, it allows us to extract the logarithmic correction in Eq.~\eqref{eq:FH_formula} originating from the Fermi point. 

Unlike $\tilde{\cal G}$, $\mathcal{G}_F$ has the additional discontinuity at $k=-k_F$.
This additional discontinuous point is related to that at $k = k_F$ by the reflection $k\mapsto -k$ as 
\begin{align}
    \mathcal{G}_F(-k_F)
    =
    U_F \mathcal{G}_F(k_F)^\mathsf{T} U_F^\dag,\quad 
    U_F = e^{2\im t |v_F| k_F \sigma_z}. 
\end{align}
Since transposition and conjugation by a unitary matrix does not change the matrix determinant, the above equation implies that the two discontinuous points contribute equally to the logarithmic coefficients of the Toeplitz determinant. We can therefore take half of the logarithmic coefficient obtained from the Toeplitz determinant for $\mathcal{G}_F$ as the contribution from the actual Fermi point $k=k_F$ to $\Delta(z)$. That is,
\begin{align}\label{eq:Delta_G_F}
    [\Delta(z)]_{\log }= \frac{1}{2}\sum_{k_F}\qty[\log\det(zI-\mathrm{T}[\mathcal{G}_F])]_{\log }, 
\end{align}
where $[f]_{\log}$ denotes the coefficient of function $f$ proportional to $\log \ell$, and $\sum_{k_F}$ stands for the summation over the Fermi points of the initial Hamiltonian. 

To apply the Fisher-Hartwig formula to the block-Toeplitz matrix generated by $\mathcal{G}_F$, it is convenient to rewrite $\mathrm{T}[\mathcal{G}_F]$ as 
\begin{align}
    \mathrm{T}[\mathcal{G}_F]_{ii'}
    &=\delta_{i,i'}\sigma_0 + \frac{1}{L}\sum_k e^{\im k(i-i')} \chi_{[-k_F,k_F]}(k)[M(k-k_F)-\sigma_0]
    \\
    &=\delta_{i,i'}\sigma_0 + \frac{1}{L}\sum_{k\in [-k_F,k_F]} e^{\im k(i-i')} [M(k-k_F)-\sigma_0]
    \\
    &= \delta_{i,i'}\sigma_0-[XX^\dag]_{ii'}, \label{eq:T_XX}
\end{align}
where 
\begin{align}
    X_{i,n}=\frac{1}{\sqrt{L}}\mqty(\sqrt{1-r}e^{\im \frac{2\pi (n_0+n)}{L}(i-|v_F|t)}  
    \\ 
    \sqrt{1+r}e^{\im \frac{2\pi (n_0+n)}{L}(i+|v_F|t)} ), 
\end{align}
with 
\begin{align}
    i=1,2,...,\ell,\quad n_0=-\frac{Lk_F}{2\pi},\quad n=0,1,...,N,\quad N =\frac{Lk_F}{\pi}.  
\end{align}
Here, we neglected the phase factor $e^{2\im |v_F| k_F t\sigma_z}$ in Eq.~\eqref{eq:M} because it represents a unitary transformation and does not change the determinant $\det \mathrm{T}[\mathcal{G}_F]$. Substituting Eq.~\eqref{eq:T_XX} into Eq.~\eqref{eq:Delta_G_F}, we obtain 
\begin{align}
    [\log\det(zI-\mathrm{T}[\mathcal{G}_F])]_{\log } =\qty[\log\det(I+\frac{X^\dag X}{z-1})]_{\log }. \label{eq:zI-T}
\end{align}
The matrix elements of $X^\dag X$ in the above equation reads 
\begin{align}
    [X^\dag X]_{nn'}
    &= 
    \frac{1}{L}\sum_{i=1}^\ell 
    [(1-r)e^{\im \frac{2\pi}{L}(i-v_Ft)(n'-n)}
    +
    (1+r)e^{\im \frac{2\pi}{L}(i+v_Ft)(n'-n)}].\label{eq:XX}
\end{align}
Taking the limit $L\to\infty$ with $\ell/N$ fixed, Eq.~\eqref{eq:XX} reduces to the Toeplitz matrix as 
\begin{align}
    [X^\dag X]_{nn'}
    = 
    \int_{0}^{2\pi}\frac{dx}{2\pi} e^{\im x(n'-n)}[(1-r)\chi_{[0,1]}(x+v_F\zeta)+(1+r)\chi_{[0,1]}(x-v_F\zeta)]. \label{eq:XX_toeplitz}
\end{align}
Substituting Eq.~\eqref{eq:XX_toeplitz} into Eq.~\eqref{eq:zI-T}, we obtain 
\begin{align}
    \log\det[I+\frac{X^\dag X}{z-1}] 
    = 
    \log\det \mathrm{T}[q_z], \label{eq:logdetT[gz]}
\end{align}
where 
\begin{align}
    q_z(x) = 1+\frac{1-r}{z-1}\chi_{[0,1]}(x+|v_F|\zeta)+\frac{1+r}{z-1}\chi_{[0,1]}(x-|v_F|\zeta).\label{eq:q_z}
\end{align}

We now apply the Fisher-Hartwig formula to the Toeplitz determinant in Eq.~\eqref{eq:logdetT[gz]}. 
On one hand, when $2|v_F|\zeta>1$, $q_z(x)$ reads 
\begin{align}\label{eq:q_z}
    q_z(x)
    =  1 + \Theta(x + |v_F|\zeta) \Theta(1 - |v_F|\zeta - x) \frac{1-r}{z-1} + \Theta(x - |v_F|\zeta) \Theta(1 + |v_F|\zeta - x) \frac{1+r}{z-1}.
\end{align}
Applying Eqs.~\eqref{eq:FH_formula} and \eqref{eq:FH_formula_coef} to Eq.~\eqref{eq:logdetT[gz]} with Eq.~\eqref{eq:q_z}, we obtain 
\begin{align}\label{eq:FH_result1}
    [\log\det\mathrm{T}[q_z]]_{\log}= \frac{1}{2\pi^2} \left( \log^2 \frac{z-r}{z-1}  + \log^2 \frac{z+r}{z-1} \right).
\end{align}
On the other hand, when $2|v_F|\zeta<1$, $q_z(x)$ reads 
\begin{align}
    q_z(x)= 1 + \Theta(x + |v_F|\zeta) \Theta(1 - |v_F| \zeta - x) \frac{1-r}{z-1} + \Theta(x-1+|v_F|\zeta) \Theta(|v_F|\zeta -x) \frac{2}{z-1}+\Theta(x - |v_F|\zeta) \Theta(1 + |v_F|\zeta - x) \frac{1+r}{z-1}.
\end{align}
In this case, Eqs.~\eqref{eq:FH_formula} and \eqref{eq:FH_formula_coef} yield 
\begin{align}\label{eq:FH_result2}
    [\log\det(zI-\mathrm{T}[\mathcal{G}_F])]_{\log }= \frac{1}{4\pi^2} \left( \log^2 \frac{z-r}{z-1}  + \log^2 \frac{z+r}{z-1}  +\log^2 \frac{z-r}{z+1} +\log^2 \frac{z+r}{z+1}  \right).
\end{align}
Combining Eqs.~\eqref{eq:FH_result1} and \eqref{eq:FH_result2}, we obtain 
\begin{multline}\label{eq:FH_result_sum}
    [\log\det(zI-\mathrm{T}[\mathcal{G}_F])]_{\log }= \frac{\Theta(2|v_F| \zeta-1)}{2\pi^2} \left( \log^2 \frac{z-r}{z-1}  + \log^2 \frac{z+r}{z-1} \right)
    \\
     +\frac{\Theta(1-2|v_F| \zeta) }{4\pi^2} \left( \log^2 \frac{z-r}{z-1}  + \log^2 \frac{z+r}{z-1}  +\log^2 \frac{z-r}{z+1} +\log^2 \frac{z+r}{z+1}  \right).
\end{multline}
Substituting Eq.~\eqref{eq:FH_result_sum} into Eq.~\eqref{eq:Delta_G_F} and taking the derivative with respect to $z$, we obtain  
\begin{multline}\label{eq:D_G_log}
    \qty[D_\Gamma(\mu)]_{\log}= \frac{\Theta(2|v_F| \zeta-1)}{\pi^2} \left( \Theta(\mu - r) \left(\frac{1}{z-r}+\frac{1}{1-z}\right)  + \Theta(\mu +r) \left( \frac{1}{z+r} +\frac{1}{1-z} \right) \right) 
    \\+ \frac{\Theta(1-2 |v_F| \zeta)}{2\pi^2} \Bigg(  \Theta(\mu - r) \left(\frac{1}{z-r}+\frac{1}{1-z}\right)  + \Theta(\mu +r) \left( \frac{1}{z+r} +\frac{1}{1-z} \right) \\-  \Theta(r-\mu) \left(\frac{1}{z-r} - \frac{1}{1+z}\right)  - \Theta(-\mu -r) \left( \frac{1}{z+r} - \frac{1}{1+z} \right) \Bigg).
\end{multline}
Finally, inserting Eq.~\eqref{eq:D_G_log} into Eq.~\eqref{eq:dos_and_dos}, we arrive at Eq.~\eqref{eq:logarithmic-dos-correction} in the main text. 
\end{document}